\documentclass[aps,prd,twocolumn,superscriptaddress,nofootinbib]{revtex4-1}

\usepackage{latexsym}
\usepackage{amsmath}
\usepackage{amssymb}
\usepackage{amsfonts}
\usepackage{bm}
\usepackage{physics}
\usepackage[table,x11names]{xcolor}
\usepackage{color}
\definecolor{purple}{rgb}{0.5,0,0.5}
\definecolor{blue}{rgb}{0.0,0,0.9}
\definecolor{prdblue}{rgb}{0.133,0.118,0.498}
\usepackage[colorlinks=true, pdfstartview=FitV, linkcolor=prdblue, citecolor= prdblue, urlcolor=prdblue]{hyperref}

\usepackage{supertabular}
\usepackage{placeins}
\usepackage{epsfig}
\usepackage{graphicx}

\def\tstrut{\vrule height3.25ex depth0pt width0pt} 

\begin{document}

\title{Fully-heavy hexaquarks as three-quarkonium states}

\author{Ruitian Li}
\email[]{liruitian@mail.dlut.edu.cn}
\affiliation{Institute of Theoretical Physics, School of Physics, Dalian University of Technology, \\
		No.2 Linggong Road, Dalian, Liaoning, 116024, People’s Republic of China}
\author{Xuan Luo}
\affiliation{School of Physics and Optoelectronics Engineering, Anhui University, \\
		Hefei, Anhui 230601, People’s Republic of China}

\author{J.~Segovia}
\email[]{jsegovia@upo.es}
\affiliation{Departamento de Sistemas F\'\i sicos, Qu\'\i micos y Naturales, Universidad Pablo de Olavide, Avenida Rectora Rosario Valpuesta 1, 41089, Dos Hermanas, Sevilla, Spain.}

\author{Hao Sun}
\email{haosun@dlut.edu.cn}
\affiliation{Institute of Theoretical Physics, School of Physics, Dalian University of Technology, \\
	No.2 Linggong Road, Dalian, Liaoning, 116024, People’s Republic of China}

\author{P.G. Ortega}
\email[]{pgortega@usal.es}
\affiliation{Departamento de F\'isica Fundamental, Universidad de Salamanca, E-37008 Salamanca, Spain}
\affiliation{Instituto Universitario de F\'isica
Fundamental y Matem\'aticas (IUFFyM), Universidad de Salamanca, E-37008 Salamanca, Spain}

\date{\today}

\begin{abstract}
We study systems of three $S$-wave quarkonia, built from the fundamental and first excited $0^{-+}$ and $1^{--}$ states, in the charm and bottom sectors. The two-body interactions are the non-local and energy-dependent meson-meson kernels derived from a constituent quark model through the resonating group method, which describe the fully-heavy $T_{\psi\psi}$ and $T_{\Upsilon\Upsilon}$ tetraquark candidates as coupled-channels meson-meson states. The three-body problem is solved with the Gaussian expansion method in a fully coupled-channels basis that includes all combinations of identical and non-identical mesons. Resonances are identified by means of the complex scaling method.
In the charm sector, within the explored space of $S$-wave three-quarkonium channels and for the accessible rotation angles, no bound state nor resonance is found in any $J^{PC}$ sector with $J\leq3$. The most attractive configuration, $\eta_c(2S)\psi(2S)\psi(2S)$, requires an increase of about $20\%$ of the quark-model potential to develop a resonance.
In the bottom sector, the stronger attraction between excited bottomonia, together with the larger reduced masses, produces bound states of the uncoupled $\Upsilon(2S)\Upsilon(2S)\Upsilon(2S)$ and $\eta_b(2S)\Upsilon(2S)\Upsilon(2S)$ channels, even though none of their two-body subsystems is bound. The coupling to the lower three-meson channels shifts them upwards by about $9$--$10$ MeV, turning them into narrow resonances lying just below their thresholds: a $3^{--}$ state with $M=30069^{+1}_{-6}$ MeV and $\Gamma=2.8^{+2.0}_{-0.5}$ MeV, and a $2^{-+}$ state with $M=30045^{+1}_{-6}$ MeV and $\Gamma=2.3^{+1.7}_{-0.3}$ MeV. Within the model uncertainty these states may cross their thresholds, so they should be regarded as near-threshold three-body structures.
\end{abstract}


\maketitle


\section{INTRODUCTION}
\label{sec:introduction}

The observation of structures in the di-$J/\psi$ and $J/\psi\psi(2S)$ invariant mass spectra by the LHCb, CMS and ATLAS collaborations~\cite{LHCb:2020bwg, CMS:2023owd, ATLAS:2023bft} has opened a new chapter in hadron spectroscopy, the one of fully-heavy multiquark states. These states, with minimal quark content $c\bar c c\bar c$, have been interpreted as compact tetraquarks, diquark-antidiquark configurations, or meson-meson coupled-channels effects~\cite{Karliner:2016zzc, Wu:2016vtq, Bedolla:2019zwg, Gordillo:2020sgc, Dong:2020nwy, Ortega:2023pmr}, and they constitute a privileged laboratory to study the dynamics of heavy quarks, since light-quark degrees of freedom and Goldstone-boson exchanges play no role.

In a previous work~\cite{Ortega:2023pmr} we studied the $c\bar c-c\bar c$ system as a coupled-channels problem of two charmonia, $\eta_c$, $J/\psi$, $\eta_c(2S)$ and $\psi(2S)$, interacting through the non-local kernels derived from a constituent quark model (CQM)~\cite{Vijande:2004he, Segovia:2008zz} by means of the resonating group method (RGM)~\cite{Wheeler:1937zza}. A rich spectrum of resonances and virtual states was obtained, with candidates for the $T_{\psi\psi}(6200)$, $T_{\psi\psi}(6600)$, $T_{\psi\psi}(6900)$ and $T_{\psi\psi}(7200)$ structures. The same framework has been recently extended to the fully-bottom sector~\cite{Ortega:2026bbbb}, where a spectrum of $T_{\Upsilon\Upsilon}$ candidates between the $\eta_b(1S)\eta_b(1S)$ and $\Upsilon(2S)\Upsilon(2S)$ thresholds was predicted.

A natural question that arises from these studies is whether the same quark-exchange dynamics can bind, or produce resonances in, systems of \emph{three} quarkonia. Three-body hadronic molecules have been proposed as a powerful tool to elucidate the nature of the underlying two-body states~\cite{Liu:2024uxn}, and the observation of triple $J/\psi$ production in proton-proton collisions by the CMS collaboration~\cite{CMS:2021qsn} shows that final states with three quarkonia are experimentally accessible at the LHC. From the theoretical point of view, three-quarkonium systems are especially clean: all the interactions are flavor-blind, the constituent mesons are compact and the meson-meson interaction is entirely generated by short-range quark rearrangement.

Systems of three charmonia have recently attracted theoretical attention. In Ref.~\cite{Pan:2024ple}, the triple-$J/\psi$ system was studied with the GEM using phenomenological $J/\psi J/\psi$ potentials tuned to produce a shallow two-body bound state, finding triple-$J/\psi$ bound states and Efimov-like excitations for all the parameter sets considered. QCD sum rules also predict triple-$\eta_c$ ($0^{-+}$) and triple-$J/\psi$ ($1^{--}$) states $0.24$ and $0.12$ GeV below the corresponding thresholds~\cite{Xu:2025tri}. Both studies rely, either explicitly or implicitly, on an attractive interaction between ground-state charmonia, whereas a recent lattice QCD calculation finds repulsive $\eta_c\eta_c$ ($0^{++}$) and $J/\psi J/\psi$ ($2^{++}$) $S$-wave interactions~\cite{Meng:2024czd}. A calculation in which the meson-meson interaction is derived from the underlying quark dynamics, rather than assumed, is therefore desirable.

The three-body problem with RGM kernels presents, however, some specific difficulties. First, the meson-meson interaction is non-local. Second, it is energy dependent through the normalization kernel, and the energy of a two-meson subsystem embedded in a three-body system is not uniquely defined. Third, the excited channels, which are expected to be the most attractive ones, lie well above the lowest three-body threshold, so that any structure found there is a resonance that must be identified with appropriate techniques.

In this work we address these issues by solving the three-body problem with the Gaussian expansion method (GEM)~\cite{Hiyama:2003cu, Kamimura:1988zz}, treating the non-local kernels exactly in momentum space, fixing the pair energy self-consistently, and identifying resonances with the complex scaling method (CSM)~\cite{Aguilar:1971ve, Balslev:1971vb, Ho:1983lwa, Moiseyev:1998gjp, Aoyama:2006hrz, Myo:2014ypa}.

Beyond the particular application to fully-heavy hexaquarks, the present work provides a microscopic framework for the description of three-hadron systems in which the interactions between their constituents are derived from the underlying quark dynamics. In particular, the simultaneous treatment of non-locality, energy dependence, channel coupling and the three-body continuum allows us to investigate the emergence of hadronic structures without introducing additional phenomenological parameters specifically adjusted to the three-body sector. The formalism developed here is not restricted to systems of three quarkonia and can, in principle, be extended to other three-hadron systems in which quark-rearrangement mechanisms and coupled-channel effects play a relevant role.

The manuscript is organized as follows. In Sec.~\ref{sec:theory} we summarize the two-body interaction and describe in detail the three-body formalism, the treatment of the energy dependence and the complex scaling method. The results for the charm and bottom sectors are presented and discussed in Sec.~\ref{sec:results}, and we summarize in Sec.~\ref{sec:summary}.


\section{THEORETICAL FORMALISM}
\label{sec:theory}

\subsection{Meson-meson interaction}
\label{sec:twobody}

The interaction between quarks and antiquarks is modeled with the constituent quark model (CQM) of Refs.~\cite{Vijande:2004he, Segovia:2008zz}. For systems composed only of heavy quarks, Goldstone-boson exchanges do not contribute, and the dynamics is governed by a one-gluon exchange potential, supplemented by its gluon-annihilation counterpart, together with a screened confining interaction. We use the parameters fixed in earlier studies~\cite{Segovia:2008zz}, without any additional fit. A complete account of the model and of the explicit form of the potentials can be found in Refs.~\cite{Ortega:2023pmr, Ortega:2026bbbb}; for the sake of completeness, we summarize below its most relevant features.

Lattice QCD calculations show that, for static quarks, multi-gluon exchanges give rise to an attractive interaction growing linearly with the interquark distance~\cite{Bali:2000gf}. In the presence of light sea quarks, however, this linear rise is screened at large distances, which ultimately results in the breaking of the color string between the quark and the antiquark~\cite{Bali:2005fu}. This behavior is incorporated through the confining potential
\begin{equation}
V_{\text{CON}}(\vec r\,)=\Big[-a_c\big(1-e^{-\mu_c r}\big)+\Delta\Big]
(\vec\lambda^c_i\cdot\vec\lambda^c_j) \,,
\end{equation}
where $\vec{\lambda}^c$ denote the color Gell-Mann matrices and $a_c$, $\mu_c$ and $\Delta$ are parameters of the model. This form reproduces a linear potential at short distances and tends to a constant value as $r\to\infty$.

The short-range, perturbative part of the interaction is described by an effective one-gluon exchange (OGE), obtained from the quark-gluon vertex
\begin{equation}
\mathcal L_{qqg}=i\sqrt{4\pi\alpha_s} \, \bar\psi \gamma^\mu G_\mu^c \lambda^c \psi \,.
\end{equation}
The strong coupling $\alpha_s$ is taken to depend on the scale through
\begin{equation}
\alpha_s(\mu)=
\frac{\alpha_0}
{\ln\!\left[\left(\mu^2+\mu_0^2\right)/\Lambda_0^2\right]} \,,
\end{equation}
where $\mu$ stands for the reduced mass of the interacting pair and $\alpha_{0}$, $\mu_{0}$ and $\Lambda_{0}$ are model parameters. The resulting central potential reads
\begin{align}
V_{\text{OGE}}(\vec{r}\,) &= \frac{1}{4} \alpha_{s} (\lambda_{q}^{c}\cdot \lambda_{\bar q}^{c}) \Bigg[ \frac{1}{r}
- \frac{(\vec{\sigma}_{q}\cdot\vec{\sigma}_{\bar q})}{6m_{q}m_{\bar q}}  \frac{e^{-r/r_{0}(\mu)}}{r r_{0}^{2}(\mu)} \Bigg] \,,
\end{align}
with $\vec{\sigma}$ the Pauli spin matrices. The contact spin-spin term is regularized by a smearing radius that scales with the reduced mass of the pair, $r_0(\mu)=\hat{r}_0/\mu$.
 Besides the $t$-channel gluon exchange, a quark and an antiquark can also interact through their annihilation into a gluon in the $s$-channel, $q\bar q\to g\to q\bar q$. In momentum space, this contribution takes the form~\cite{Faessler:1982qt}
\begin{align}\label{eq:OGEani}
V_{\text{Anh,OGE}}(\vec{q}) =& \frac{\alpha_s}{8\pi^2m_{q}m_{\bar q}}
\left( \frac{4}{9} - \frac{1}{12} \vec \lambda_1 \cdot \vec \lambda_2 \right)\nonumber\\ &
\left( \frac{3}{2} + \frac{1}{2} \vec \sigma_1 \cdot \vec \sigma_2 \right)
\left( \frac{1}{2} - \frac{1}{2} \vec \tau_1 \cdot \vec \tau_2 \right).
\end{align}

The quarkonium wave functions are obtained by solving the two-body Schr\"odinger equation with the GEM~\cite{Segovia:2016xqb, Hiyama:2003cu}.

The interaction between two quarkonia $A$ and $B$ is obtained from the RGM~\cite{Wheeler:1937zza}, with a wave function $\Psi=\mathcal A[\phi_A\phi_B\chi_L\sigma_{ST}\xi_c]$, where the antisymmetrizer $\mathcal A=(1-P_Q)(1-P_{\bar Q})$ acts on the identical heavy quarks and antiquarks.
The full interaction between the two color-singlet mesons can be separated into a direct kernel, with no quark exchange, and an exchange kernel, arising from quark rearrangement. The direct potential reads
\begin{align}
&
V_{D}(\vec{P}',\vec{P}_{i}) = \sum_{i\in A, j\in B} \int d\vec{p}_{A'} d\vec{p}_{B'} d\vec{p}_{A} d\vec{p}_{B} \times \nonumber \\
&
\times \phi_{A'}^{\ast}(\vec{p}_{A'}) \phi_{B'}^{\ast}(\vec{p}_{B'})
V_{ij}(\vec{P}',\vec{P}_{i}) \phi_{A}(\vec{p}_{A}) \phi_{B}(\vec{p}_{B}) \,,
\end{align}
where $V_{ij}$ is the CQM potential between the quark $i$ and the quark $j$ of the mesons $A$ and $B$, respectively.
As the direct interaction between two color singlets is very small, the meson-meson interaction is dominated by the exchange kernel~\cite{Ortega:2023pmr},
\begin{equation}
K_E(\vec P',\vec P_i)=H_E(\vec P',\vec P_i)-E_T\,N_E(\vec P',\vec P_i) \,,
\end{equation}
which is non-local and energy dependent.
The exchange Hamiltonian and normalization can be written as
\begin{subequations}
\begin{align}\label{eq:exchangeV}
&
H_{E}(\vec{P}',\vec{P}_{i}) = \int d\vec{p}_{A'}
d\vec{p}_{B'} d\vec{p}_{A} d\vec{p}_{B} d\vec{P} \phi_{A'}^{\ast}(\vec{p}_{A'}) \times \nonumber \\
&
\times  \phi_{B'}^{\ast}(\vec{p}_{B'})
{\cal H}(\vec{P}',\vec{P}) P_{\bar Q} \left[\phi_A(\vec{p}_{A}) \phi_B(\vec{p}_{B}) \delta^{(3)}(\vec{P}-\vec{P}_{i}) \right] \,,\\
&
N_{E}(\vec{P}',\vec{P}_{i}) = \int d\vec{p}_{A'}
d\vec{p}_{B'} d\vec{p}_{A} d\vec{p}_{B} d\vec{P} \phi_{A'}^{\ast}(\vec{p}_{A'}) \times \nonumber \\
&
\times  \phi_{B'}^{\ast}(\vec{p}_{B'})
P_{\bar Q} \left[\phi_A(\vec{p}_{A}) \phi_B(\vec{p}_{B}) \delta^{(3)}(\vec{P}-\vec{P}_{i}) \right] \,,
\end{align}
\end{subequations}
where ${\cal H}$ denotes the Hamiltonian at quark level.

We split the exchange Hamiltonian into an interaction part $V$, a relative kinetic part $K$ and the internal energies of the mesons. Using the prior-post symmetric form, the effective partial-wave interaction between two-meson channels $\beta$ (with threshold $M_\beta$) and $\beta'$ reads
\begin{align}\label{eq:Veff}
\mathcal V_{\beta'\beta}(p',p;E)&=V_{\beta'\beta}(p',p)+K_{\beta'\beta}(p',p) \nonumber\\
&+\big(\bar M_{\beta'\beta}-E\big)\,N_{\beta'\beta}(p',p) \,,
\end{align}
with $\bar M_{\beta'\beta}=(M_{\beta'}+M_\beta)/2$, and $E$ the total energy of the two-meson system. Only the potential $V$ contains the information on the quark-quark interaction of the CQM, whereas $K$ and $N$ are fixed by the antisymmetrization and by the meson wave functions.

For non-identical mesons, the kernels are computed for the symmetrized states $(|AB\rangle+(-1)^{\xi}|BA\rangle)/\sqrt2$, with $\xi=L+S-J_A-J_B$, which ensures the correct symmetry of the four-quark wave function~\cite{Ortega:2023pmr}. As a consequence, and as far as the quark content is concerned, the quarkonia behave as identical bosons carrying an internal label $\{\eta_Q,\eta_Q',\psi_Q,\psi_Q'\}$, where $\psi_Q$ stands for $J/\psi$ ($\Upsilon(1S)$) and the prime for the $2S$ excitation. For $L=0$ the pair channels are $^1S_0$ ($PP$ and $VV$)~\footnote{Here $P$ denotes a pseudoscalar and $V$ a vector meson.}, $^3S_1$ ($PV$ and non-identical $VV$) and $^5S_2$ ($VV$), the $^3S_1$ wave of two identical vector mesons being forbidden. Transitions between $C=+1$ ($PP$, $VV$ with $S=0,2$) and $C=-1$ ($PV$, $VV$ with $S=1$) pairs vanish by charge conjugation.

\subsection{Three-body Hamiltonian and basis}
\label{sec:threebody}

We consider a system of three quarkonia with masses $m_i$ and positions $\vec r_i$  ($i=\{1,2,3\}$). For each choice of spectator $k$ we define the Jacobi coordinates
\begin{equation}
\vec\rho_k=\vec r_i-\vec r_j \,, \qquad
\vec\lambda_k=\vec r_k-\frac{m_i\vec r_i+m_j\vec r_j}{m_i+m_j} \,,
\end{equation}
and their conjugate momenta $\vec p_k$ and $\vec q_k$, with $(i,j,k)$ a cyclic permutation of $(1,2,3)$ . The three-body Hamiltonian is
\begin{equation}\label{eq:H3}
H=\sum_{i=1}^3 m_i+T+\sum_{k=1}^3\mathcal V_k(E_k) \,,
\end{equation}
where $T$ is the internal kinetic energy and $\mathcal V_k(E_k)$ is the pair interaction of Eq.~\eqref{eq:Veff} acting on the pair $(i,j)$, evaluated at the pair energy $E_k$ (Sec.~\ref{sec:energy}). The pair interaction may change the identity of the two mesons, so the three-body channels are coupled. The spectator is not affected by the interaction, and its momentum in the three-body center of mass frame, $\vec q_k$, is conserved, independently of the masses of the pair before and after the transition.

Since the three quarkonia are treated as identical bosons with an internal label, the total wave function must be symmetric under the exchange of any two mesons (including their internal label, spin and coordinates). We build the basis from functions with the spectator in position 1,
\begin{equation}
\psi_{c,n}=\phi_n(\vec\rho_1,\vec\lambda_1)\,\big[[s_2s_3]_{S_{23}}s_1\big]_{S}\,|f_1;f_2f_3\rangle \,,
\end{equation}
where the configuration $c$ specifies the spectator $f_1$, the pair $f_2f_3$ and the pair spin $S_{23}$, and symmetrize them as
\begin{equation}
\Psi_{c,n}=\sum_{P\in S_3}P\,\psi_{c,n} \,.
\end{equation}
This construction automatically generates the three rearrangement channels of the GEM~\cite{Hiyama:2003cu}, and treats on equal footing the cases of three identical mesons, two identical mesons or three different mesons. The required configurations are, for each multiset, one per distinct spectator and allowed $S_{23}$. In the present calculation we restrict the basis to total orbital angular momentum $L=0$, with $\ell_\rho=\ell_\lambda=0$ in each Jacobi set, and to $S$-wave pair interactions, so that $J=S$ and $P=(-1)^3=-1$. The $C$ parity is the product of the intrinsic ones, $C=(-1)^{n_V}$ with $n_V$ the number of vector mesons. For identical mesons in the pair, Bose symmetry requires $S_{23}$ even.

The spatial functions are products of Gaussians,
\begin{equation}
\phi_n(\vec\rho,\vec\lambda)=\mathcal N_n\,e^{-\eta_{n_\rho}\rho^2-\zeta_{n_\lambda}\lambda^2} \,,\label{eq:gauss}
\end{equation}
with ranges $r_n=1/\sqrt{\eta_n}$ in geometric progression~\cite{Hiyama:2003cu}.

The matrix elements between symmetrized functions reduce to
\begin{equation}
\langle\Psi_a|\mathcal O|\Psi_b\rangle\propto\sum_{P\in S_3}\langle\psi_a|\mathcal O|P\psi_b\rangle \,,
\end{equation}
for any symmetric operator $\mathcal O$. Overlap, kinetic energy and mass terms are diagonal in the meson labels and are evaluated analytically.

The matrix elements of the non-local pair interaction must be computed with the bra and ket functions expressed in the Jacobi coordinates of the interacting pair $k$, which in general carry different masses if the interaction changes the meson identities. We therefore work in momentum space. In the coordinates of pair $k$, each Gaussian becomes $\tilde\phi(\vec p,\vec q)\propto e^{-\alpha p^2-\beta q^2-2\gamma\,\vec p\cdot\vec q}$. Since $\vec q_k$ is conserved, the angular integrations can be performed analytically for an $S$-wave pair interaction, giving
\begin{align}\label{eq:nonlocal}
\langle\psi_a|\mathcal V_k|\psi_b\rangle&=\mathcal C_{ab}\,(4\pi)^2\!\int_0^\infty\!dq\,q^2 \int_0^\infty dp \, p^2\int_0^\infty dp' \, {p'}^2 \nonumber\\
&\times F_a(p,q)\,\mathcal V(p,p';E_k)\,F_b(p',q) \,,
\end{align}
with
\begin{equation}
F(p,q)=\frac{\mathcal N}{8\,(\det Q_k)^{3/2}}\,e^{-\alpha p^2-\beta q^2}\,i_0(2\gamma pq) \,,
\end{equation}
where $i_0(x)=\sinh x/x$ and $Q_k$ is the quadratic form of the Gaussian in the $(\vec\rho_k,\vec\lambda_k)$ coordinate base, $\left(\begin{smallmatrix}\alpha&\gamma\\ \gamma&\beta\end{smallmatrix}\right)=Q_k^{-1}/4$. The factor $\mathcal C_{ab}$ contains the spin recoupling coefficients, obtained by projecting the bra and ket spin functions onto the pair spin $S_k$ of the kernel, and the factors $1$ or $\pm1/\sqrt2$ that connect the ordered meson labels of the three-body functions with the symmetrized two-meson states of Sec.~\ref{sec:twobody}.

\subsection{Energy dependence of the pair interaction}
\label{sec:energy}

The kernel of Eq.~\eqref{eq:Veff} depends on the energy $E_k$ of the interacting pair, which is not uniquely defined inside a three-body system. Indeed, the total energy of the three-meson system, $E_3$, is shared between the pair, the spectator and their mutual interaction, $E_3=m_k+E_k+T_{\lambda_k}+\mathcal V_i+\mathcal V_j$, with $T_{\lambda_k}$ the kinetic energy of the spectator relative to the pair, so that the pair energy is not a conserved quantity and a prescription is required.

Following~\cite{Fujiwara:2006yh}, the pair energy is self-consistently determined through

\begin{equation}\label{eq:Ek}
E_k=\Big\langle\sum_i m_i\Big\rangle-m_k+\frac13\sum_{k'=1}^3\langle T_{\rho_{k'}}+\mathcal V_{k'}(E_{k'})\rangle \,,
\end{equation}
where $m_k$ is the mass of the spectator, $\langle\sum_i m_i\rangle$ is the rest mass of the state averaged over the three-meson channels and the last term is the average internal energy of the interacting pairs, with $T_{\rho_k}$ the relative kinetic energy of the pair $k$.
Here the sum runs over the three interacting pairs, labeled by their spectator $k'$, and the expectation values are taken with the full, symmetrized three-meson wave function, which contains the three Jacobi rearrangements simultaneously. Owing to the Bose symmetry of the wave function, the three pairs give identical contributions, so that the last term of Eq.~\eqref{eq:Ek} is the internal energy of any of them. On the contrary, $m_k$ is not averaged: it is the mass of the spectator in each component of the wave function, so that the pair energy is adjusted channel by channel.
The self-consistency is reached through iteration. For the resonances obtained with the CSM (Sec.~\ref{sec:csm}), the expectation values in Eq.~\eqref{eq:Ek} are computed with the bilinear form without complex conjugation of the complex-scaled eigenvector $c$, normalized as $c^{T}Sc=1$ with $S$ the overlap matrix. The pair energy then becomes complex, as corresponds to a pair in a decaying state.

In exploratory calculations, such as the search for resonances in all sectors and the trajectories of the charm sector, we use the simpler non-self-consistent choice $E_k=W-m_k$, with $W$ a reference energy equal to the threshold of the dominant channel of the state under study, which places the interacting pairs of that channel at their threshold. In this case the results do depend on $W$, which must be close to the energy of the state. The difference between the self-consistent results and those obtained with $E_k=W-m_k$ is used below as an estimate of the uncertainty associated with the prescription for the pair energy.

\subsection{Complex scaling method}
\label{sec:csm}

Resonances are identified with the CSM~\cite{Aguilar:1971ve, Balslev:1971vb, Ho:1983lwa, Moiseyev:1998gjp, Aoyama:2006hrz, Myo:2014ypa}, in which the coordinates are rotated as $\vec r\to\vec r\,e^{i\theta}$ (and momenta as $\vec p\to\vec p\,e^{-i\theta}$). The complex-scaled Hamiltonian has discrete eigenvalues for bound states and resonances, $E=E_R-i\Gamma/2$, independent of $\theta$, while the continua are rotated by an angle $-2\theta$ around each threshold. In the present case all the two-meson subsystems are unbound for the physical interaction, so the cuts start at the three-body thresholds.

In momentum space, the complex-scaled Hamiltonian evaluated between real Gaussian basis functions reads
\begin{equation}\label{eq:Hcsm}
H(\theta)=\sum_i m_i+e^{-2i\theta}\,T+\sum_k\mathcal V_k^{\theta}\,,
\end{equation}
where the rotated pair kernel is
\begin{equation}\label{eq:Vcsm}
\mathcal V^{\theta}(p,p';E)=e^{-3i\theta}\,\mathcal V\!\left(p\,e^{-i\theta},p'\,e^{-i\theta};E\right),
\end{equation}
integrated along the real momentum grid with unrotated weights in Eq.~\eqref{eq:nonlocal}. The energy dependence of the kernel is not affected by the rotation. The RGM kernels $V$, $K$ and $N$ have therefore been computed at the complex momenta $p_n e^{-i\theta}$ for $\theta=0.10$--$0.40$ in steps of $0.05$. In their evaluation, the internal integration over the momentum transferred between quarks must be performed along the rotated $q\,e^{-i\theta}$~\footnote{Integrating along the real $q$ axis with complex external momenta leads to exponentially growing integrands, as the quadratic form in the exponent of the Gaussian meson wave functions is no longer positive definite. With the rotated contour, the exponent becomes $e^{-2i\theta}$ times a positive-definite form, and the kernels are the exact analytic continuation of the real ones for $\theta<\pi/4$. }.

The accuracy of the rotated kernels has been checked by solving the two-body problem with the potential $V$ multiplied by $\lambda=1.5$, which produces bound states in the $\Upsilon(2S)\Upsilon(2S)$ $^5S_2$ and $\eta_b(2S)\Upsilon(2S)$ $^3S_1$ channels at $-7.80$ and $-7.33$ MeV, respectively. As shown in Table~\ref{tab:kertest}, the bound-state energies remain real and $\theta$ independent within $0.05$ MeV for $\theta\leq0.25$ and $0.12$ MeV for $\theta=0.30$, while the error grows rapidly for larger angles due to the limited convergence of the internal integrations. We therefore use $\theta\leq0.30$ for the physical results, and $\theta=0.35$, $0.40$ only as a control.

\begin{table}[t]
\caption{\label{tab:kertest} Two-body test of the rotated kernels: difference $|E(\theta)-E(0)|$ (in MeV) of the bound-state energy obtained with the potential $V$ multiplied by $1.5$, for which $E(0)=-7.80$ MeV ($\Upsilon'\Upsilon'$ $^5S_2$) and $-7.33$ MeV ($\eta_b'\Upsilon'$ $^3S_1$).}
\begin{ruledtabular}
\begin{tabular}{lccccccc}
$\theta$ & $0.10$ & $0.15$ & $0.20$ & $0.25$ & $0.30$ & $0.35$ & $0.40$ \tstrut \\
\hline
$\Upsilon'\Upsilon'$ & $0.003$ & $0.007$ & $0.017$ & $0.043$ & $0.11$ & $0.27$ & $0.68$ \tstrut \\
$\eta_b'\Upsilon'$ & $0.004$ & $0.009$ & $0.022$ & $0.052$ & $0.12$ & $0.29$ & $0.70$ \\
\end{tabular}
\end{ruledtabular}
\end{table}

A resonance is revealed by the CSM when it lies between the real axis and the rotated cuts of the channels into which it decays, i.e. when $|\arg(E-E_{{\rm th},c})|<2\theta$ for the open channels $c$. For the states found in this work, which lie a few MeV below the threshold of their dominant channel and about $550$--$600$ MeV above the thresholds of their decay channels, $|\arg(E-E_{{\rm th},c})|\simeq\Gamma/[2(E_R-E_{{\rm th},c})]\simeq 0.002$ rad, so that small rotation angles are sufficient. The poles found below the threshold of their dominant channel lie in the Riemann sheet that is unphysical for the open channels and physical for the closed one, which is the sheet directly connected to the physical region below that threshold. On the contrary, a pole lying above the threshold of its dominant channel, with $|\mathrm{Im}\,E|$ larger than its mass distance to that threshold, can only be properly exposed with rotation angles larger than the ones accessible here.

A state is accepted as a resonance if it is isolated from the rotated continua and its position is stable with respect to $\theta$ within the numerical accuracy; in practice, the imaginary part of the eigenvalue shows a stationary point as a function of $\theta$, around which we read the pole position. Near thresholds with strongly attractive pair interactions, the rotated continuum is distorted and produces eigenvalues with small imaginary parts that move with $\theta$; these are not considered physical.


\section{RESULTS}
\label{sec:results}

We use the experimental masses~\cite{ParticleDataGroup:2024cfk} $m_{\eta_c}=2983.9$, $m_{\eta_c(2S)}=3637.7$, $m_{J/\psi}=3096.9$ and $m_{\psi(2S)}=3686.1$ MeV in the charm sector, and $m_{\eta_b}=9398.7$, $m_{\eta_b(2S)}=9999.0$, $m_{\Upsilon(1S)}=9460.3$ and $m_{\Upsilon(2S)}=10023.4$ MeV in the bottom sector. As in Refs.~\cite{Ortega:2023pmr, Ortega:2026bbbb}, the model uncertainty is estimated by varying the strength of the interaction by $10\%$. Since $K$ and $N$ are fixed by the antisymmetrization and the meson wave functions, only the CQM potential is scaled, $V\to\lambda V$, and we explore $\lambda\in[0.9,1.1]$ and, to quantify how far a system is from binding, larger values of $\lambda$.

\subsection{Two-body input}

\begin{table}[t]
\caption{\label{tab:twobody} Scattering lengths of the diagonal $S$-wave two-meson channels with attractive or nearly vanishing interaction (convention $k\cot\delta=-1/a+\dots$, so that $a<0$ corresponds to attraction without a bound state), and minimal scaling factor $\lambda_2$ of the potential $V$ for which a two-body bound state appears. All other diagonal channels are weakly repulsive, with $a=+0.01$ to $+0.20$ fm.}
\begin{ruledtabular}
\begin{tabular}{lcccc}
& \multicolumn{2}{c}{$c\bar c$} & \multicolumn{2}{c}{$b\bar b$} \\
Channel & $a$ (fm) & $\lambda_2$ & $a$ (fm) & $\lambda_2$ \tstrut \\
\hline
$\eta_Q'\eta_Q'$ $^1S_0$ & $+0.012$ & $2.93$ & $-0.05$ & $2.40$ \tstrut \\
$\eta_Q'\psi_Q'$ $^3S_1$ & $-1.65$ & $1.29$ & $-1.27$ & $1.13$ \\
$\psi_Q'\psi_Q'$ $^1S_0$ & $-0.45$ & $2.33$ & $-0.65$ & $1.27$ \\
$\psi_Q'\psi_Q'$ $^5S_2$ & $-0.51$ & $2.22$ & $-1.78$ & $1.10$ \\
\end{tabular}
\end{ruledtabular}
\end{table}

Table~\ref{tab:twobody} summarizes the low-energy properties of the two-body interactions relevant for this work. All the channels involving a ground-state quarkonium ($\eta_Q$, $J/\psi$ or $\Upsilon(1S)$) are weakly repulsive, with scattering lengths between $+0.01$ and $+0.20$ fm. This is consistent with the quark-exchange origin of the interaction: the short-range exchange kernels between compact mesons generate a repulsive core, while attraction only emerges for the more extended radial excitations. The attractive channels are $\eta_Q(2S)\psi_Q(2S)$ in $^3S_1$ and $\psi_Q(2S)\psi_Q(2S)$ in $^1S_0$ and $^5S_2$. None of them is bound for the physical interaction, but in the bottom sector the $\Upsilon(2S)\Upsilon(2S)$ $^5S_2$ and $\eta_b(2S)\Upsilon(2S)$ $^3S_1$ channels are only $10$--$13\%$ away from binding, due to both the stronger attraction and the larger reduced mass.

This repulsive character agrees with the lattice QCD results of Ref.~\cite{Meng:2024czd}, which, in our sign convention, correspond to $a(\eta_c\eta_c,\,^1S_0)=+0.104(9)$ fm and $a(J/\psi J/\psi,\,^5S_2)=+0.165(16)$ fm, to be compared with our single-channel values $+0.085$ and $+0.157$ fm, respectively. Interestingly, the lattice study attributes the repulsion to the quark-exchange (crossed) diagrams, which are precisely the ones generating our RGM kernels. In our model, the coupling to the closed channels with radially excited charmonia reduces this repulsion and turns the $S$-wave scattering lengths slightly negative ($-0.14$ and $-0.09$ fm, respectively), an effect that would deserve further lattice investigation.

\subsection{Three-body states near the lowest thresholds}

\begin{table}[t]
\caption{\label{tab:sectors} Three-body sectors studied in this work. For each $J^{PC}$ we give the lowest three-meson threshold $E_{\rm low}$ (in MeV) and the number of configurations $n_c$. In all cases the lowest state is a discretized continuum state of the lowest channel.}
\begin{ruledtabular}
\begin{tabular}{lccc}
$J^{PC}$ & Lowest channel & $E_{\rm low}$ & $n_c$  \tstrut \\
\hline
\multicolumn{4}{c}{$c\bar c$} \tstrut \\
$0^{-+}$ & $\eta_c\eta_c\eta_c$ & $8951.7$ & $20$  \\
$1^{--}$ & $\eta_c\eta_cJ/\psi$ & $9064.7$ & $28$ \\
$1^{-+}$ & $\eta_cJ/\psi J/\psi$ & $9177.7$ & $10$\\
$2^{-+}$ & $\eta_cJ/\psi J/\psi$ & $9177.7$ & $14$\\
$2^{--}$ & $J/\psi J/\psi J/\psi$ & $9290.7$ & $8$ \\
$3^{--}$ & $J/\psi J/\psi J/\psi$ & $9290.7$ & $6$ \\
$0^{--}$ & $J/\psi J/\psi\psi(2S)$ & $9879.9$ & $2$ \\
\hline
\multicolumn{4}{c}{$b\bar b$} \tstrut \\
$0^{-+}$ & $\eta_b\eta_b\eta_b$ & $28196.1$ & $20$ \\
$1^{--}$ & $\eta_b\eta_b\Upsilon$ & $28257.7$ & $28$ \\
$1^{-+}$ & $\eta_b\Upsilon\Upsilon$ & $28319.3$ & $10$ \\
$2^{-+}$ & $\eta_b\Upsilon\Upsilon$ & $28319.3$ & $14$ \\
$2^{--}$ & $\Upsilon\Upsilon\Upsilon$ & $28380.9$ & $8$ \\
$3^{--}$ & $\Upsilon\Upsilon\Upsilon$ & $28380.9$ & $6$ \\
$0^{--}$ & $\Upsilon\Upsilon\Upsilon(2S)$ & $28944.0$ & $2$ \\
\end{tabular}
\end{ruledtabular}
\end{table}

We first study the lowest states of each $J^{PC}$ sector with the full coupled-channels basis, which includes all the three-meson channels with the given quantum numbers. The results are summarized in Table~\ref{tab:sectors}. We have used $N_\rho=N_\lambda=12$ Gaussians between $0.15$ and $30$~fm for both coordinates, and we have checked the stability of the results with $N_\rho=N_\lambda=14$. In all sectors, for both charm and bottom, the lowest eigenvalue lies above the lowest three-body threshold, i.e., they are discretized continuum states of the lowest channel. Hence, there are no three-quarkonium bound states below the lowest thresholds. This result is a direct consequence of the repulsive character of the interactions between ground-state quarkonia, and the coupling to higher channels does not provide enough attraction to change it.

\subsection{Single-channel analysis of the excited channels}

\begin{table}[t]
\caption{\label{tab:single} Three-meson channels with attractive pair interactions, solved without coupling to other channels. For the charm sector we give the minimal scaling factor $\lambda_3$ of the potential for which a three-body bound state appears; for the bottom sector, the energy $E_B$ (in MeV) relative to the channel threshold for the physical interaction ($\lambda=1$). A dash indicates that no genuine three-body bound state has been identified below the dimer+meson threshold for $\lambda\leq2$ ($\eta_Q'\psi_Q'\psi_Q'$, $S=1$) and $\lambda\leq3$ ($\psi_Q'\psi_Q'\psi_Q'$, $S=2$).}
\begin{ruledtabular}
\begin{tabular}{lccc}
Channel & $S$ & $c\bar c$: $\lambda_3$ & $b\bar b$: $E_B$ ($\lambda=1$) \tstrut \\
\hline
$\eta_Q'\psi_Q'\psi_Q'$ & $0$ & $\simeq 1.18$ & $-6.2$ \tstrut \\
$\eta_Q'\psi_Q'\psi_Q'$ & $1$ & -- & unbound \\
$\eta_Q'\psi_Q'\psi_Q'$ & $2$ & $\simeq1.18$ & $-10.0$ \\
$\eta_Q'\eta_Q'\psi_Q'$ & $1$ & $\simeq1.26$ & unbound \\
$\psi_Q'\psi_Q'\psi_Q'$ & $1$ & $\simeq1.85$ & $-4.7$ \\
$\psi_Q'\psi_Q'\psi_Q'$ & $2$ & -- & unbound \\
$\psi_Q'\psi_Q'\psi_Q'$ & $3$ & $\simeq1.80$ & $-10.8$ \\
\end{tabular}
\end{ruledtabular}
\end{table}

To understand the dynamics of the excited channels, we first solve them without coupling to the rest of the channels. The results are given in Table~\ref{tab:single}. In the charm sector no channel is bound for the physical interaction. The $\eta_c(2S)\psi(2S)\psi(2S)$ system with $S=0$ or $2$, in which the three pairs are attractive ($\eta_c(2S)\psi(2S)$ in $^3S_1$ and $\psi(2S)\psi(2S)$ in $^1S_0$ or $^5S_2$), binds for $\lambda\gtrsim1.18$, well before any of its two-body subsystems, while the $\psi(2S)\psi(2S)\psi(2S)$ system requires $\lambda\simeq1.8$. In the bottom sector, on the contrary, four three-body bound states appear already for $\lambda=1$, the deepest being $\Upsilon(2S)\Upsilon(2S)\Upsilon(2S)$ with $S=3$ ($-10.8$ MeV) and $\eta_b(2S)\Upsilon(2S)\Upsilon(2S)$ with $S=2$ ($-10.0$ MeV). Since none of the two-body subsystems is bound for $\lambda=1$, these are Borromean states~\cite{Zhukov:1993aw}, a well-known three-body phenomenon related to the existence of near-threshold attraction in the pairs~\cite{Efimov:1970zz}. The total spin plays an important role: for $S=3$ all pairs are in the most attractive $^5S_2$ channel, while for $S=2$ the $\eta_b(2S)\Upsilon(2S)$ pairs are in $^3S_1$ and the $\Upsilon(2S)\Upsilon(2S)$ one in $^5S_2$.

\begin{table}[t]
\caption{\label{tab:radii} Spatial structure of the uncoupled Borromean three-bottomonium bound states for $\lambda=1$: binding energy $E_B$ (in MeV) relative to the channel threshold, root-mean-square distances between the centers of pseudoscalar-vector ($d_{PV}$) and vector-vector ($d_{VV}$) meson pairs, and root-mean-square radius $R_{3M}$ of the meson distribution with respect to the center of mass (in fm). The last two rows correspond to the potential scaled by $\lambda$ so that the uncoupled states reproduce the binding of the coupled-channel poles of Table~\ref{tab:bbres}.}
\begin{ruledtabular}
\begin{tabular}{lccccc}
Channel & $J^{PC}$ & $E_B$ & $d_{PV}$ & $d_{VV}$ & $R_{3M}$ \tstrut \\
\hline
$\eta_b'\Upsilon'\Upsilon'$ & $0^{-+}$ & $-6.2$ & $0.63$ & $0.65$ & $0.37$ \tstrut \\
$\eta_b'\Upsilon'\Upsilon'$ & $2^{-+}$ & $-10.0$ & $0.57$ & $0.57$ & $0.33$ \\
$\Upsilon'\Upsilon'\Upsilon'$ & $1^{--}$ & $-4.7$ & -- & $0.69$ & $0.40$ \\
$\Upsilon'\Upsilon'\Upsilon'$ & $3^{--}$ & $-10.8$ & -- & $0.57$ & $0.33$ \\
$\eta_b'\Upsilon'\Upsilon'$ ($\lambda=0.889$) & $2^{-+}$ & $-0.67$ & $1.10$ & $1.09$ & $0.63$ \tstrut \\
$\Upsilon'\Upsilon'\Upsilon'$ ($\lambda=0.884$) & $3^{--}$ & $-1.15$ & -- & $0.98$ & $0.57$ \\
\end{tabular}
\end{ruledtabular}
\end{table}

To gain further insight into the nature of these Borromean states, we analyze their spatial structure. We define the root-mean-square distance between the centers of two constituent mesons, $d_{ij}=\sqrt{\langle(\vec r_i-\vec r_j)^2\rangle}$, evaluated separately for pseudoscalar-vector ($d_{PV}$) and vector-vector ($d_{VV}$) pairs, and the root-mean-square radius of their distribution,
\begin{equation}
R_{3M}=\sqrt{\frac13\sum_{i=1}^3\langle(\vec r_i-\vec R_{\rm cm})^2\rangle}\,,\qquad \vec R_{\rm cm}=\frac{\sum_i m_i\vec r_i}{\sum_i m_i}\,.
\end{equation}
These quantities, evaluated from the normalized bound-state wave functions, are given in Table~\ref{tab:radii}. For $\lambda=1$, the distances between the meson centers, $d\simeq0.57$--$0.69$ fm, are comparable to the intrinsic size of the radially excited bottomonia in the same model, whose root-mean-square quark-antiquark separations are around $0.50$ fm for the $\Upsilon(2S)$ and the $\eta_b(2S)$, i.e., root-mean-square radii of about $0.25$ fm with respect to the meson center. Hence, the three mesons overlap sizably, and the uncoupled Borromean states are compact three-meson configurations rather than spatially extended molecules, as expected for an attraction generated by short-range quark exchange; accordingly, the most bound states are also the most compact ones.

The size of these states, however, depends strongly on their binding. In order to estimate the spatial extension of the resonances discussed below, whose dominant component is the excited channel, we have reduced the scaling factor of the potential so that the uncoupled states reproduce the binding of the coupled-channel poles, $E-E_{\rm th}\simeq-1.15$ MeV for the $3^{--}$ and $-0.67$ MeV for the $2^{-+}$ state (Table~\ref{tab:bbres}). This gives intermeson distances $d\simeq1.0$--$1.1$ fm and $R_{3M}\simeq0.57$--$0.63$ fm (Table~\ref{tab:radii}). As expected, the mesons separate as the binding decreases and the distances between the meson centers are about twice the quark-antiquark size of the constituent bottomonia, so that the mesons largely retain their identity and their overlap is moderate. This estimate should be regarded as indicative, since in the full calculation the reduction of the binding is due to the coupling to open channels rather than to a weaker attraction. Even so, the overlap found at short distances suggests that contributions not included in the present framework, discussed in Sec.~\ref{sec:discussion}, may be relevant for a quantitative description of these states.

\subsection{Coupled channels and complex scaling: resonances}

The states of Table~\ref{tab:single} lie well above the lowest thresholds of their sectors (about $1.8$ GeV in the charm and $1.7$ GeV in the bottom sector), so that, once the coupling to the lower channels is included, they can only appear as resonances. We have searched for them with the CSM in all sectors.

\begin{table*}[t]
\caption{\label{tab:bbres} Three-bottomonium resonances obtained with the CSM for the physical interaction ($\lambda=1$). Energies are given in MeV relative to the threshold of the dominant channel, $E_{\rm th}$, as a function of the rotation angle $\theta$ (in rad) and for four basis sizes $N=N_\rho=N_\lambda$. The last two columns give the mass and width, read in the region $\theta=0.15$--$0.30$ (with $N=18$), with errors from the variation $\lambda\in[0.9,1.1]$, taking the threshold as upper limit of the mass and the width at the threshold crossing as lower limit of the width.}
\begin{ruledtabular}
\begin{tabular}{lcccccccc}
$J^{PC}$ ($E_{\rm th}$) & $N$ & $\theta=0.10$ & $0.15$ & $0.20$ & $0.25$ & $0.30$& $M$ (MeV) & $\Gamma$ (MeV) \tstrut \\
\hline
$3^{--}$, $\Upsilon'\Upsilon'\Upsilon'$ & $12$ & $-1.62-1.19i$ & $-1.40-1.33i$ & $-1.22-1.40i$ & $-1.04-1.49i$ & $-0.77-1.61i$ & $30069^{+1}_{-6}$ & $2.8^{+2.0}_{-0.5}$ \tstrut \\
($30070.2$) & $14$ & $-1.26 -1.00i$ & $-1.22 -1.18i$ & $-1.17-1.27i$ & $-1.07-1.31i$ & $-0.89 -1.30i$ &  & \\
 & $16$ & $-0.96 -1.21i$ &  $-1.09 -1.30i$ & $-1.13-1.34i$ &  $-1.12-1.35i$ & $-1.03-1.32i$ & & \\
 & $18$ & $-1.06 -1.60i$ & $-1.17 -1.45i$ &  $-1.18-1.40i$ &  $-1.16-1.38i$ & $-1.07-1.36i$ &  & \\
$2^{-+}$, $\eta_b'\Upsilon'\Upsilon'$ & $12$ & $-1.05 -1.04i$ & $-0.85-1.14i$ & $-0.72-1.20i$ & $-0.58-1.31i$ & $-0.36 -1.51i$ & $30045^{+1}_{-6}$ & $2.3^{+1.7}_{-0.3}$ \\
($30045.8$) & $14$ & $-0.79 -0.84i$ & $-0.74 -0.99i$ & $-0.68-1.08i$ & $-0.60-1.14i$ & $-0.42 -1.28i$ &  & \\
 & $16$ &  $-0.54 -0.96i$ & $-0.63 -1.05i$ & $-0.66-1.11i$ & $-0.63-1.15i$ & $-0.54-1.19i$ &   & \\
 & $18$ &  $-0.57 -1.25i$ & $-0.67-1.18i$ & $-0.69-1.16i$ & $-0.67-1.17i$ & $-0.58-1.21i$ &  & \\
\end{tabular}
\end{ruledtabular}
\end{table*}

\begin{figure}[t]
\includegraphics[width=\columnwidth]{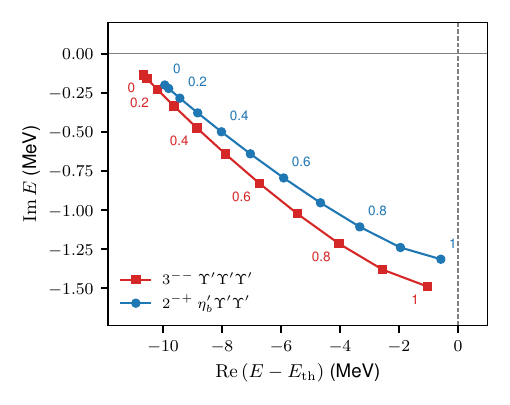}
\caption{\label{fig:gcont} Trajectories of the three-bottomonium poles in the complex energy plane as a function of the factor $g$ that multiplies the transition kernels between different two-meson channels (values of $g$ indicated next to the points), obtained with rotated kernels, $\theta=0.25$, $N=12$ and self-consistent pair energy. Energies are relative to the threshold of the dominant channel. The small imaginary part at $g=0$ is a finite-basis effect.}
\end{figure}

\subsubsection{Bottom sector}

For bottomonium, we obtain two resonances. The results for the physical interaction are summarized in Table~\ref{tab:bbres}. The first one, with $J^{PC}=3^{--}$, is dominated by the $\Upsilon(2S)\Upsilon(2S)\Upsilon(2S)$ channel and lies about $1.15$ MeV below its threshold, with a width  $\Gamma\simeq2.8$ MeV. The second one, with $J^{PC}=2^{-+}$, is dominated by $\eta_b(2S)\Upsilon(2S)\Upsilon(2S)$ and lies about $0.7$ MeV below its threshold, with  $\Gamma\simeq2.3$ MeV. The dependence on the rotation angle decreases markedly with the size of the basis: for the $3^{--}$ state, the real part varies by $0.45$ MeV between $\theta=0.20$ and $0.30$ with $N=12$, but only by about $0.1$ MeV with $N=16$ and $18$, where the pole is essentially stationary. With $N=18$ the position is converged within $0.05$ MeV and the width within $0.1$--$0.2$ MeV, giving $E-E_{\rm th}\simeq-1.15-1.38i$ MeV. The same behavior is found for the $2^{-+}$ state: with $N=18$ the real part varies by about $0.1$ MeV and the imaginary part by $0.06$ MeV between $\theta=0.20$ and $0.30$, the results being converged within $0.05$ MeV in the position and $0.1$ MeV in the width, which gives $E-E_{\rm th}\simeq-0.67-1.17i$ MeV, i.e. $\Gamma\simeq2.3$ MeV.

To establish the origin of the resonances, we multiply the transition kernels that change the identity of the interacting mesons by a factor $g$, and follow the poles continuously from $g=0$, where the three-meson channels are decoupled, to the physical value $g=1$. As shown in Fig.~\ref{fig:gcont}, the resonances are the continuation of the bound states of the uncoupled excited channels, at around $-10$ MeV. The coupling to the lower channels, such as $\Upsilon(1S)\Upsilon(2S)\Upsilon(2S)$ or $\eta_b(1S)\Upsilon(2S)\Upsilon(2S)$, is effectively repulsive: it shifts the poles upwards by about $9$--$10$ MeV, bringing them close to their thresholds, and provides a small width.

The self-consistent pair energy is $\varepsilon=E_k-(W-m_k)\simeq (3+0.8i)$ MeV for these states, and its effect is to lower the poles by about $0.5$ MeV with respect to the calculation with $\varepsilon=0$ (interacting pairs of the dominant channel at their threshold), which we take as an estimate of the uncertainty associated with the pair-energy prescription.

The $0^{-+}$ state of $\eta_b(2S)\Upsilon(2S)\Upsilon(2S)$, which is bound by $6.2$ MeV in the single-channel calculation, is pushed above its threshold by the coupling to the lower channels: following the pole as a function of $g$, it crosses the threshold at $g\simeq0.7$ and becomes a broad structure ($\Gamma\simeq7$ MeV) that cannot be identified as a resonance with the accessible rotation angles. No resonance is found in the $0^{--}$, $1^{-+}$ and $2^{--}$ sectors, in agreement with the absence of bound states in the corresponding single-channel calculations. In the $1^{--}$ sector, no isolated eigenvalue is found below the $\Upsilon(2S)\Upsilon(2S)\Upsilon(2S)$ and $\Upsilon(1S)\Upsilon(2S)\Upsilon(2S)$ thresholds: the bound state of the uncoupled $\Upsilon(2S)\Upsilon(2S)\Upsilon(2S)$ channel with $S=1$ is pushed above its threshold by the coupling to the lower channels, as in the $0^{-+}$ case.

\begin{figure*}[t]
\includegraphics[width=0.85\textwidth]{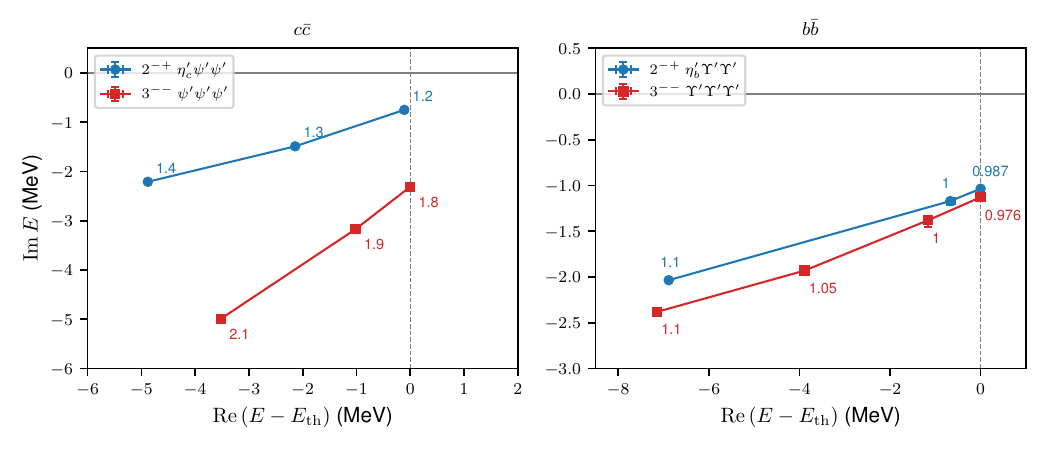}
\caption{\label{fig:traj} Trajectories of the three-quarkonium resonances in the complex energy plane as a function of the scaling factor $\lambda$ of the potential. Energies are relative to the threshold of the dominant channel. Left: charm sector, $2^{-+}$ $\eta_c(2S)\psi(2S)\psi(2S)$ and $3^{--}$ $\psi(2S)\psi(2S)\psi(2S)$ states (results for $\theta=0.15$  and $E_k=W-m_k$). Right: bottom sector, $2^{-+}$ $\eta_b(2S)\Upsilon(2S)\Upsilon(2S)$ and $3^{--}$ $\Upsilon(2S)\Upsilon(2S)\Upsilon(2S)$ states ($\theta=0.25$). For $\lambda=1$, the error bars show the spread over $\theta=0.15$--$0.30$. For $\lambda$ below the corresponding threshold-crossing values, the bottomonium pole trajectories enter a region of the complex energy plane that cannot be reliably explored with the rotation angles accessible in the present calculation; the subsequent evolution of the poles is therefore not determined.}
\end{figure*}

The dependence of the $3^{--}$ and $2^{-+}$ resonances on the strength of the potential is shown in Fig~\ref{fig:traj}. Both states move along similar trajectories, as expected from heavy-quark spin symmetry, since the $\eta_b(2S)$ and $\Upsilon(2S)$ are spin partners. For $\lambda=1.1$ they lie $7$ MeV below their thresholds, with $\Gamma\simeq4$--$5$ MeV, while they cross their thresholds at $\lambda\simeq0.976$ ($3^{--}$) and $\lambda\simeq0.987$ ($2^{-+}$), where their widths are reduced to $\Gamma\simeq2.3$ and $2.1$ MeV, respectively. Below these values the pole moves into the region $|\arg(E-E_{\rm th})|>2\theta$, which is not exposed by the rotation (Sec.~\ref{sec:csm}). Therefore, for $\lambda\lesssim0.98$ these states become structures above threshold whose properties cannot be determined with the present rotation angles. Taking the variation $\lambda\in[0.9,1.1]$ as an estimate of the model uncertainty, and the threshold as upper limit of the mass  and the width at the threshold crossing as lower limit of the width, we obtain
\begin{align}
3^{--}&: \quad M=30069^{+1}_{-6}\text{ MeV}\,,\quad \Gamma=2.8^{+2.0}_{-0.5}\text{ MeV}\,, \nonumber\\
2^{-+}&: \quad M=30045^{+1}_{-6}\text{ MeV}\,,\quad \Gamma=2.3^{+1.7}_{-0.3}\text{ MeV}\,, \nonumber
\end{align}
to which numerical uncertainties of about $0.1$ MeV in the mass and $0.2$ MeV in the width, and an uncertainty of about $0.5$ MeV associated with the pair-energy prescription, should be added.  The quoted uncertainties reflect the variation of the interaction strength within the region in which the poles can be reliably identified by the complex scaling method. They should therefore not be interpreted as covering the full interval $\lambda\in[0.9,1.1]$, since the pole trajectories cannot be followed beyond the threshold crossings with the presently accessible rotation angles. It is important to distinguish between the emergence of attractive three-bottomonium configurations, the identification of resonance poles, and the precise location of such poles with respect to their dominant thresholds. Consequently, our results indicate two near-threshold three-bottomonium candidates, whose precise pole positions and resonance properties are sensitive to the details of the interaction. The mass of the $2^{-+}$ state is also affected by the experimental uncertainty of the $\eta_b(2S)$ mass.

\subsubsection{Charm sector}

For the physical interaction, no resonance is found in any sector in the regions around the thresholds containing at least one attractive pair ($J/\psi\psi(2S)\psi(2S)$, $\psi(2S)\psi(2S)\psi(2S)$, $\eta_c(2S)\psi(2S)\psi(2S)$, $\eta_c(2S)\eta_c(2S)\psi(2S)$, $\eta_c\eta_c(2S)\psi(2S)$, $\eta_c(2S)J/\psi\psi(2S)$ and $\eta_c\psi(2S)\psi(2S)$). The only eigenvalues not lying on the rotated continua are found a few MeV above the $\eta_c(2S)\psi(2S)\psi(2S)$ and $\eta_c(2S)\eta_c(2S)\psi(2S)$ thresholds, with imaginary parts that grow with $\theta$; they correspond to the distortion of the rotated continuum near a threshold with strongly attractive pairs and are not physical.

The trajectories obtained by increasing the potential, Fig.~\ref{fig:traj}, show that the $2^{-+}$ $\eta_c(2S)\psi(2S)\psi(2S)$ state appears as a narrow resonance just below its threshold for $\lambda\simeq1.2$, and lies $2$ MeV below it, with $\Gamma\simeq3$ MeV, for $\lambda=1.3$. This value of $\lambda$ is close to the one required to bind the uncoupled channel,  $\lambda\simeq1.18$, the coupling to the lower channels again producing an upward shift and a small width. The $3^{--}$ $\psi(2S)\psi(2S)\psi(2S)$ state requires $\lambda\simeq1.80$, with $\Gamma\simeq6$--$10$ MeV for $\lambda=1.9$--$2.1$. Since an increase of the interaction of at least $20\%$ lies beyond the estimated model uncertainty, we conclude that the present model does not predict three-charmonium bound states or resonances, although the $\eta_c(2S)\psi(2S)\psi(2S)$ system in $0^{-+}$ or $2^{-+}$ is the closest candidate.

Our results are at variance with the triple-$J/\psi$ and triple-$\eta_c$ bound states predicted in Refs.~\cite{Pan:2024ple, Xu:2025tri}. In the present framework, the interaction between ground-state charmonia is repulsive, in line with lattice QCD~\cite{Meng:2024czd}, and no three-body attraction can overcome it. Moreover, the Efimov mechanism invoked in Ref.~\cite{Pan:2024ple} requires near-resonant two-body interactions, a condition that is not fulfilled by our $J/\psi J/\psi$ kernels, whose scattering lengths are an order of magnitude smaller than the size of the mesons. Only for the radially excited bottomonia does the two-body attraction become strong enough to generate three-body states.

\subsection{Discussion}
\label{sec:discussion}

The different behavior of the charm and bottom sectors can be understood from the two-body input. The quark-exchange interaction between ground-state quarkonia is repulsive in both sectors, so no three-body state appears near the lowest thresholds. For the radially excited mesons, which are more extended, the exchange kernels become attractive. In the bottom sector this attraction is stronger, and the larger masses reduce the kinetic energy cost of localizing the three mesons. As a result, the excited three-bottomonium channels are Borromean bound states in the uncoupled calculation, and resonances in the full coupled-channels one.

From the experimental point of view, the predicted $J^{PC}=3^{--}$ and $2^{-+}$ three-bottomonium candidates are located in the invariant-mass region $30.04$--$30.07$~GeV. Their dominant configurations contain radially excited bottomonia, but the coupling to lower three-quarkonium channels provides possible decay mechanisms through which these structures could be investigated.

In particular, the decay of the $3^{--}$ candidate into $\Upsilon(1S)\Upsilon(2S)\Upsilon(2S)$ represents an interesting possibility owing to the experimentally accessible leptonic decay modes of the vector bottomonia. For the $2^{-+}$ candidate, channels such as $\eta_b(1S)\Upsilon(2S)\Upsilon(2S)$ are allowed, although the experimental reconstruction of the pseudoscalar bottomonium introduces additional difficulties.

The observation of triple-$J/\psi$ production in proton-proton collisions~\cite{CMS:2021qsn} demonstrates that multi-quarkonium final states can be investigated at the LHC. Nevertheless, the production and reconstruction of three-bottomonium systems, particularly those involving radially excited states, are expected to be considerably more challenging.

Given the proximity of the predicted structures to their dominant thresholds, an experimental analysis should ideally consider not only the possible presence of resonance peaks but also threshold enhancements and distortions of the invariant-mass distributions associated with coupled-channel dynamics. A quantitative prediction of the corresponding line shapes, production rates and branching fractions would require a dedicated analysis beyond the scope of the present work.

Finally, we comment on the limitations of the present calculation. We have restricted the basis to $L=0$ and the pair interactions to $S$ waves; the $D$-wave kernels and the $S$--$D$ couplings are about two orders of magnitude smaller than the $S$-wave ones and are not expected to modify our conclusions. 

A further approximation inherent in the present approach is the description of the six-quark system in terms of three color-singlet quarkonia interacting through pairwise RGM kernels. Although these kernels incorporate the underlying quark-rearrangement dynamics between two mesons, irreducible three-body contributions arising from the simultaneous exchange of quarks among the three clusters are not explicitly included.

Likewise, configurations in which the six constituent quarks are not organized into three color-singlet quarkonia are not explicitly incorporated as independent degrees of freedom. Such configurations could become particularly relevant at short intermeson distances, where the overlap between the constituent hadrons is sizable, as found for the deeply bound Borromean states of Table~\ref{tab:radii}. An explicit assessment of these contributions would require an extension of the present framework towards a more general six-quark description. Nevertheless, the calculation reported here provides a useful starting point for identifying the structures that can emerge solely from the pairwise interactions between quarkonia.

It should also be emphasized that the constituent quarkonia are treated as stable particles in the present three-body Hamiltonian. Accordingly, the resonance widths obtained through the complex scaling method originate from the coupling to the three-quarkonium channels explicitly included in our calculation. Additional decay mechanisms, such as heavy quark-antiquark annihilation into lighter hadrons and hadronic or radiative transitions of the radially excited constituent quarkonia, are not explicitly taken into account as open decay channels. These mechanisms may contribute to the physical widths of the predicted structures, particularly for configurations involving pseudoscalar bottomonia. While the width of the $\Upsilon(2S)$, $31.98\pm2.63$ keV~\cite{ParticleDataGroup:2024cfk}, is negligible on this scale, only an upper limit of $24$ MeV is available for that of the $\eta_b(2S)$~\cite{ParticleDataGroup:2024cfk}. A width of the $\eta_b(2S)$ of a few MeV, comparable to the one obtained here for the $2^{-+}$ state, would therefore contribute significantly to its physical width, whereas the width of the $3^{--}$ state, composed of $\Upsilon(2S)$ mesons, should be representative. The quoted widths should therefore be understood as those associated with the three-meson coupled-channel dynamics considered in this work, rather than as complete predictions of the physical decay widths.

The prescription for the pair energy in the three-body system introduces an additional uncertainty, of about $0.5$ MeV in the pole positions. Finally, the accuracy of the rotated kernels limits the rotation angle to $\theta\lesssim0.3$; a more precise evaluation of the internal integrations in the kernels would allow for larger angles, which are required to study structures lying above the threshold of their dominant channel, such as the $0^{-+}$ and $1^{--}$ states discussed above.


\section{SUMMARY}
\label{sec:summary}

We have studied systems of three $S$-wave quarkonia in the charm and bottom sectors, using the meson-meson interactions derived from a constituent quark model via the resonating group method, which have been previously applied to the $T_{\psi\psi}$ and $T_{\Upsilon\Upsilon}$ tetraquark candidates~\cite{Ortega:2026bbbb,Ortega:2023pmr}. The three-body problem has been solved with the Gaussian expansion method in a coupled-channels basis that includes all the combinations of $\eta_Q$, $\eta_Q(2S)$, $J/\psi$ ($\Upsilon(1S)$) and $\psi(2S)$ ($\Upsilon(2S)$). The non-local kernels have been treated exactly in momentum space, the energy dependence has been fixed self-consistently, and resonances have been identified with the complex scaling method.

No three-quarkonium bound states are found below the lowest thresholds, as a consequence of the repulsive interaction between ground-state quarkonia. In the charm sector no resonance is found for the physical interaction; the most attractive configuration, $\eta_c(2S)\psi(2S)\psi(2S)$, requires an increase of about $20\%$ of the potential to develop a resonance. In the bottom sector, the excited channels $\Upsilon(2S)\Upsilon(2S)\Upsilon(2S)$ and $\eta_b(2S)\Upsilon(2S)\Upsilon(2S)$ support Borromean bound states when solved alone. The coupling to the lower channels shifts them upwards by about $9$--$10$ MeV and gives them a small width, so that we predict two narrow near-threshold resonances, a $3^{--}$ state with $M=30069^{+1}_{-6}$ MeV and $\Gamma=2.8^{+2.0}_{-0.5}$ MeV, and a $2^{-+}$ state with $M=30045^{+1}_{-6}$ MeV and $\Gamma=2.3^{+1.7}_{-0.3}$ MeV, which may cross their thresholds within the model uncertainty. Within the present framework, the emergence of these structures is intimately connected with the attraction between radially excited bottomonia generated by quark-exchange dynamics. Their experimental observation, together with a determination of their quantum numbers and decay properties, would provide valuable information on the interplay between quark-rearrangement mechanisms, few-body dynamics and coupled-channel effects in fully-heavy multiquark systems. In particular, it would help establish whether the mechanisms invoked in the description of fully-heavy tetraquarks can also give rise to more complex multihadron structures.

\begin{acknowledgments}
This work has been partially funded
by HADRON-2030 which receives
funding from the European Union’s Horizon Europe research and innovation programme
under Grant Agreement No. 101292522; COST Action CA24159 'Structure and Spectroscopy of Hadrons Research Project (SHARP)',
supported by COST (European Cooperation in Science and Technology);
the Spanish MICIU/AEI/10.13039/501100011033 grant No. PID2025-171348NB-I00 and
PID2022-140440NB-C22; Junta de Castilla y León grant
SA091P24 under program EDU/841/2024; Junta de Andalucía under contract no. PAIDI FQM-370.
H.S. is supported by the National Natural Science Foundation of China (Grant No.12075043).
\end{acknowledgments}

\bibliography{paper3meson}

\end{document}